\documentclass[journal,twoside]{IEEEtran}
\usepackage[T1]{fontenc}

\usepackage{amsmath}
\usepackage{graphicx}
\usepackage{booktabs}
\usepackage{multirow}
\usepackage{array}
\usepackage{newtxmath}
\usepackage{bm}
\usepackage{xcolor}
\usepackage{algorithm}
\usepackage{algpseudocode}
\usepackage{cite}
\usepackage{url}
\usepackage{stfloats}

\newcommand{\HASPA}{\text{HASPA}}
\newcommand{\iHASPA}{\text{iHASPA}}
\newcommand{\HASA}{\text{HASA}}
\newcommand{\F}{\mathcal{F}}
\providecommand{\Finv}{}\renewcommand{\Finv}{\mathcal{F}^{-1}}
\newcommand{\pfo}{p_{f_1}}
\newcommand{\pft}{p_{f_2}}
\newcommand{\pfd}{p_{\Delta f}}

\graphicspath{{figs/}}

\title{Transcranial Ultrasound Focus Localization Using the Parametric Array Effect}
\author{Pradosh~P.~Dash, Scott~Schoen~Jr., and Costas~D.~Arvanitis%
\thanks{This work has been submitted to the IEEE for possible publication. Copyright may be transferred without notice, after which this version may no longer be accessible.}%
\thanks{Corresponding author: Pradosh P. Dash.}%
\thanks{P.~P.~Dash is with the George W. Woodruff School of Mechanical Engineering, Georgia Institute of Technology, Atlanta, GA 30332 USA (e-mail: ppdash@gatech.edu).}%
\thanks{S.~Schoen~Jr. is with the School of Electrical and Computer Engineering, Georgia Institute of Technology, Atlanta, GA 30332 USA.}%
\thanks{C.~D.~Arvanitis is with the George W. Woodruff School of Mechanical Engineering and the Wallace H. Coulter Department of Biomedical Engineering, Georgia Institute of Technology and Emory University, Atlanta, GA 30332 USA.}}
\begin{document}
\bstctlcite{IEEEexample:BSTcontrol}
\maketitle

\begin{abstract}
Verifying the location of the focus is critical for safe and effective transcranial focused ultrasound (tFUS), yet it still relies largely on MRI. We investigate whether the parametric array effect offers a simpler means. When the therapeutic beam is transmitted at two nearby frequencies near 1~MHz, nonlinear mixing generates a 100~kHz difference-frequency field whose 15~mm wavelength crosses the skull with tenfold less phase aberration and can be recorded outside the head. We develop the heterogeneous angular spectrum parametric array model (\HASPA), which predicts both fields through the skull in minutes on a laptop, and its inverse (\iHASPA), and evaluate them against nonlinear full-wave simulations through a micro-CT human skull model. The external field is detected (1.1~kPa, 33~dB below the primaries, for 2~MPa per tone in focus) and scales with the square of the transmitted pressure, confirming its nonlinear origin. \HASPA\ reproduces the full-wave reference (external field correlation 0.98, focus within 1.5~mm). In \HASPA, the external wavefront tilts in proportion to the lateral displacement of the focus (9.5~mrad/mm) while remaining nearly insensitive to focal depth. Using this tilt to correct the model phase, \iHASPA\ recovers the lateral position of foci steered by 2 to 4~mm to within 0.15~mm, even with deliberately wrong skull models, from a single measurement plane sampled at 7.5~mm. These simulations, anchored to a full-wave reference, indicate that the wavefront tilt can verify the lateral targeting of tFUS during treatment, and motivate experimental validation.
\end{abstract}


\section{Introduction}
\label{sec:Introduction}
\IEEEPARstart{T}{ranscranial} focused ultrasound (tFUS) delivers acoustic energy to deep brain targets without incisions. It is used to open the blood--brain barrier for drug delivery \cite{mcdannold2012temporary,lipsman2018bbb,anastasiadis2021pnas,schoen2022addr,guo2024natcommun}, to deliver cellular therapeutics to brain tumors \cite{alkins2013focused}, to ablate tissue in movement disorders \cite{elias2016thalamotomy}, and, at low intensity, to modulate neural activity \cite{legon2014}, now in a growing number of clinical trials \cite{murphy2025itrusst}. In all of these, the heterogeneous skull aberrates the beam and can shift the focus by millimeters, so every treatment raises the same question: was the energy delivered to the intended target? In neuromodulation, where the biological response is subtle, a missed target can produce a false-negative result and confound a trial \cite{murphy2025itrusst}.

Current verification rests on a few modalities. MR thermometry and MR acoustic radiation force imaging locate the focus \cite{mcdannold2008arfi,kaye2011arfi,phipps2019arfi}, but require the scanner, a compatible transducer, and, for the latter, exposures that approach therapeutic levels. Passive acoustic mapping localizes microbubble emissions \cite{arvanitis2017pam}, not the pressure field. Outside the scanner, targeting relies on neuronavigation and CT-based simulation \cite{aubry2003ct}, with registration errors of several millimeters in vivo \cite{wu2018neuronav} and no measurement to confirm the result. Pulse-echo imaging cannot see the focus through the skull \cite{schoen_trans-skull_2020}, and transcranial Doppler and functional ultrasound image blood flow, not the therapeutic beam \cite{song2019functional,shen20233d,vert2024transcranial,dinsmore2022clinical}.

\begin{figure*}[!tp]
\centering
\includegraphics[width=\textwidth]{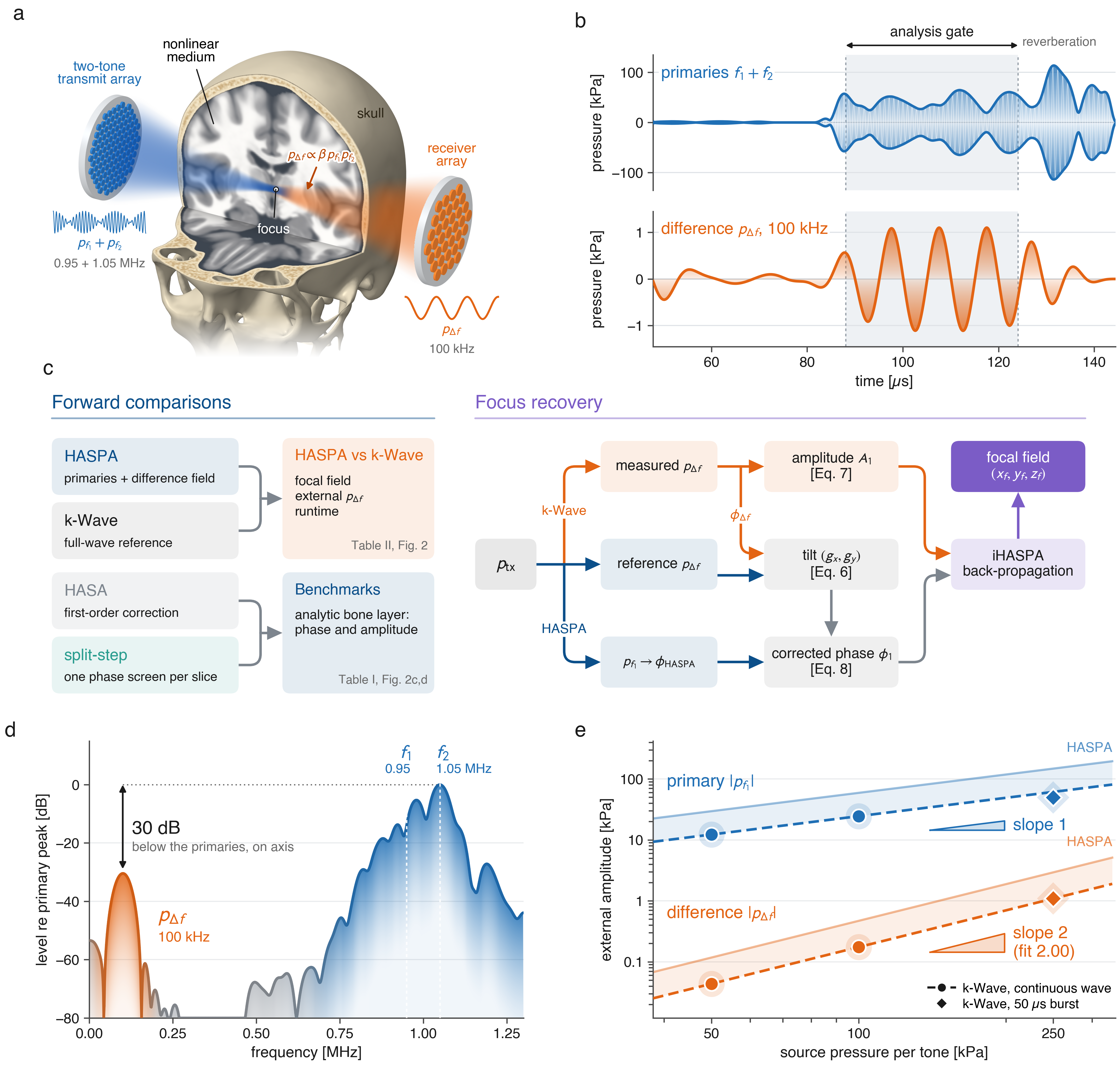}
\caption{A beacon generated at the therapeutic focus, and how the study reads it. (a)~Concept (illustration, beams and waveforms not to scale; benchmark skull~\cite{aubry2022benchmark}, MNI152 brain template~\cite{fonov2011mni}; $\beta$ is uniform in the model): two primaries ($\pfo+\pft$) mix at the focus; the difference field $\pfd$ crosses the far skull layer to an external receiver. (b)~On-axis signal at the receiver plane (k-Wave, $0.25$~MPa per tone): primaries (top) and $100$~kHz component (bottom); the shaded gate avoids reverberant arrivals. (c)~Model comparisons (left) and focus recovery (right): the measured beacon gives the amplitude $A_1$ and, against the \HASPA\ reference, the tilt $(g_x,g_y)$ that corrects the carrier phase. (d)~Spectrum of the gated on-axis signal. (e)~Scaling with source pressure in three k-Wave runs ($30~\mu$s gate, central $6\times6$~mm); dashed, power laws through k-Wave; solid, \HASPA; shading, their offset. The primaries are still building up in the $50~\mu$s burst (diamond).}
\label{fig:schematic}
\end{figure*}

The parametric array effect \cite{westervelt1963parametric,hamilton1998nonlinear} may offer a simpler means. When two nearby frequencies $f_1$ and $f_2$ are transmitted together, the nonlinearity of the medium generates, where the beams overlap at high amplitude, a secondary wave at $\Delta f=|f_2-f_1|$. This wave carries information about the high-frequency focus at a frequency ten times lower, and therefore suffers ten times less skull aberration and leaves the head largely intact (Fig.~\ref{fig:schematic}). We previously characterized nonlinear effects in highly focused fields \cite{dash2021jasa} and proposed the parametric array for monitoring tFUS \cite{dash2025jasa,dash2026thesis}. Three questions remain. Is the difference-frequency field detectable outside the skull? What does it encode about the focus, given that its wavelength cannot resolve the focal structure? Can this information be extracted fast and accurately enough to be useful during a treatment?

Here, we introduce a framework that uses the external difference-frequency field to estimate the lateral position of the focus. We establish its detectability with full-wave nonlinear simulations through a human skull; develop the heterogeneous angular spectrum parametric array model (\HASPA), which predicts the therapeutic and difference-frequency fields; and derive an inverse formulation (\iHASPA) that returns the focal position. The central finding is that useful lateral targeting information survives in a simple feature of the external field, the tilt of its wavefront, which can be read from a single plane of coarsely sampled low-frequency measurements.

\section{Methods}
\label{sec:Methods}
\HASPA\ is compared with \HASA, the first-order heterogeneous angular spectrum correction it extends \cite{schoen2020hasa}; with the split-step, which applies one phase screen per slice; and with k-Wave, the full-wave reference \cite{treeby2010kwave,treeby_modeling_2012}. Complete methods are given in Supplementary Sections~S3 and~S4, and derivations in Section~S2.

\subsection{Physical Basis}
\label{sec:physics}
We start from the Westervelt equation for a heterogeneous, weakly nonlinear medium. The acoustic Mach number is at most $10^{-3}$, so the two primaries propagate linearly and independently, and the difference-frequency field is driven by their product (quasi-linear approximation). With $\tilde{p}_{f_j}=A_je^{i\phi_j}$ and time convention $e^{-i\omega t}$, its complex amplitude obeys
\begin{equation}
\begin{split}
\nabla^2\tilde{p}_{\Delta f}+k_\Delta^2\,\tilde{p}_{\Delta f}&=q,\\
q=C_{\mathrm{nl}}\,\tilde{p}_{f_2}\tilde{p}_{f_1}^{*}&=C_{\mathrm{nl}}A_1A_2\,e^{i(\phi_2-\phi_1)},
\end{split}
\label{eq:helmholtz}
\end{equation}
with $k_\Delta=\omega_\Delta/c$, $C_{\mathrm{nl}}=\beta\omega_\Delta^2/(\rho c^4)$, sound speed $c(\mathbf{r})$, density $\rho(\mathbf{r})$ and a uniform $\beta=5.2$ in all models, slightly above the range reported for brain ($4.3$ to $4.8$ \cite{duck1990}); $\beta$ scales the amplitude of $\pfd$ but cancels in the model comparisons, and brain values would lower this amplitude by $8$ to $17\%$. Two properties follow. The source strength is the product of the primary amplitudes, so the field is generated mainly in the high-intensity region and scales as the square of the pressure; bone, where $C_{\mathrm{nl}}$ is about $1/8$ of its value in water, contributes about $1\%$ of the external field. The source phase is the difference of the primary phases, which advances along the beam at the rate $k_\Delta$ of a free wave, so contributions from all depths add coherently in the forward direction, as in Westervelt's end-fire array \cite{westervelt1963parametric}.

The external field therefore cannot resolve focal structure finer than $\lambda_\Delta/2\approx7$~mm, but its smooth phase carries low-order geometry. If a compact source at distance $L$ from the receiver plane is displaced laterally by $\delta$, the wavefront rotates by $\sin\theta\approx\delta/L$, independently of the wavelength. An axial displacement moves the source along a line on which it is already phase matched and leaves the wavefront unchanged.

\subsection{Forward Model: \HASPA}
\label{sec:forward}
Angular spectrum methods march each field from the transducer to the receiver plane and neglect reflections. \HASA\ treats the variation of sound speed as a first-order source \cite{schoen2020hasa,schoen_trans-skull_2020,schoen2022pam}. For a plane wave at normal incidence through a layer of speed $c$ and thickness $L$, this linearization gives a phase error and a spurious gain,
\begin{equation}
\Delta\phi_{\HASA}=\frac{k_0L}{2}\Bigl(1-\frac{c_0}{c}\Bigr)^{2},
\label{eq:hasa_phase}
\end{equation}
\begin{equation}
G_{\HASA}=\Bigl[1+\tfrac14k_0^2\Delta z^2(\mu-1)^2\Bigr]^{L/2\Delta z},\quad \mu=(c_0/c)^2,
\label{eq:hasa_gain}
\end{equation}
where $c_0$ and $k_0$ are the sound speed and wavenumber in water and $\Delta z$ is the step. The phase error does not vanish as $\Delta z\to0$. In bone at $1$~MHz these reach $0.7$ to $2.4$~rad and $1.4$ to $2.4$ through $7.5$~mm, and both corrupt the source in Eq.~\eqref{eq:helmholtz}.

\HASPA\ instead uses an extended split-step from seismic imaging \cite{stoffa1990splitstep,gazdag1984pspi,kessinger1992essf}. Each pixel is assigned to the nearest of a set of reference slownesses $s_j$, and
\begin{equation}
\begin{split}
\tilde{p}(z_{n+1})&=\sum_jM_j\Finv\Bigl\{e^{iK_j\Delta z}W\F\bigl\{\tilde{p}(z_n)e^{i\omega(s-s_j)\Delta z}\bigr\}\Bigr\},\\
K_j^2&=(\omega s_j)^2-k_x^2-k_y^2,
\end{split}
\label{eq:essf}
\end{equation}
where $s=1/c$, $\F$ is the lateral Fourier transform, $M_j$ selects the pixels assigned to $s_j$ and $W$ is the angular passband. Each region is propagated with the exact wavenumber of a nearby speed at every angle, and only the small residual delay is applied as a phase screen, without spurious gain. The difference field takes the same step and receives the source
\begin{equation}
e^{iK_\Delta\Delta z}\,\frac{\Delta z}{2iK_\Delta}\,W_\Delta\,\F\bigl\{C_{\mathrm{nl}}\,\tilde{p}_{f_2}\tilde{p}_{f_1}^{*}\bigr\},
\label{eq:source_step}
\end{equation}
where $K_\Delta$ and $W_\Delta$ are the axial wavenumber and passband at $\Delta f$. The primaries are multiplied by the normal-incidence transmission factor at each interface; the difference field is not, because at $100$~kHz each skull layer is a thin plate that transmits $0.92$ of the pressure. Back-propagation uses the adjoint of Eq.~\eqref{eq:essf}, which satisfies the dot-product test to $3\times10^{-4}$ through bone (Supplementary Section~S2).

\subsection{Simulations and Validation}
\label{sec:benchmark}
The skull model is a segment of an ex vivo human calvarium imaged with micro-CT and converted to sound speed and density \cite{aubry2003ct,arvanitis2015tmi} on a $150~\mu$m grid ($60\times60\times130$~mm; bone median $2165$~m/s and $1665$~kg/m$^3$). It is mirrored to form a \emph{near layer} between the transducer and the focus and a \emph{far layer} between the focus and the receiver plane at $z=122$~mm. Absorption is that of water. A $60$~mm, $F\#1$ source drives $f_1=0.95$ and $f_2=1.05$~MHz with the same focusing phase. The k-Wave runs use a $50~\mu$s burst at $250$~kPa per tone and two continuous-wave cases at $50$ and $100$~kPa. Complex amplitudes are extracted with a Hann-windowed Fourier projection on a gate aligned with the first arrival, which excludes reverberation and requires no knowledge of the skull; depths below $29$~mm are excluded. We compare the propagation models with the exact solution for a $7.5$~mm bone layer, and \HASPA\ with k-Wave in the skull geometry. Two deliberately wrong skull models test robustness: bone speed raised by $5\%$, and a lateral shift of $1$~mm.

\subsection{Sensitivity to Focal Displacement}
\label{sec:info_methods}
The focus is moved in \HASPA\ by refocusing the source from $52$ to $68$~mm in depth, and laterally to nominal positions of $\pm1$, $\pm2$ and $\pm4$~mm. The change of the external field is measured as one minus its normalized complex correlation with the field of the nominal focus. The wavefront tilt is the lateral phase gradient of $r=uv^{*}$, where $u$ is the displaced and $v$ the reference field, so that the skull phase common to both cancels:
\begin{equation}
g_x=\frac{1}{k_\Delta\Delta}\arg\Bigl[\sum_{D}r(x+\Delta,y)\,r^{*}(x,y)\Bigr],
\label{eq:tilt}
\end{equation}
and likewise for $g_y$, where $\Delta$ is the receiver pitch and $D$ a disc of $25$~mm radius. Because the source is extended along the beam, the sensitivity is calibrated on the steered \HASPA\ fields as a slope $s_g$, $g=s_g\delta$.

\subsection{Inverse Reconstruction: \iHASPA}
\label{sec:inverse}
\iHASPA\ converts the measured field on the receiver plane into an estimate of the primary field there and back-propagates it (Fig.~\ref{fig:schematic}c). First, the source is recovered from three planes spaced by $\Delta z$,
\begin{equation}
\F\{q\}\approx W_\Delta\bigl[\partial_z^2P_{\Delta f}+K_\Delta^2P_{\Delta f}-\F\{\Lambda_\Delta\tilde{p}_{\Delta f}\}\bigr],
\label{eq:source}
\end{equation}
where $P_{\Delta f}=\F\{\tilde{p}_{\Delta f}\}$ and $\Lambda_\Delta=k_{\Delta,0}^2(1-c_0^2/c^2)$, with $k_{\Delta,0}=\omega_\Delta/c_0$. The primary amplitude follows as $A_1\simeq\sqrt{|q|/C_{\mathrm{nl}}}$, assuming $A_1\approx A_2$ (the two differ by $5\%$ on average at the receiver plane in k-Wave). Second, the amplitude is given the \HASPA\ phase $\phi_{\HASPA}$ of the primary for the nominal focus, corrected by the lateral offset $(\delta_x,\delta_y)=(g_x,g_y)/s_g$ read from the tilt:
\begin{equation}
\begin{split}
\phi_1=\phi_{\HASPA}+k_1\Bigl[&\sqrt{(x-\delta_x)^2+(y-\delta_y)^2+L^2}\\
&-\sqrt{x^2+y^2+L^2}\Bigr],
\end{split}
\label{eq:tiltphase}
\end{equation}
where $L$ is the distance from the nominal focus to the plane. Third, $A_1e^{i\phi_1}$ is back-propagated through the skull model, and the focus is taken as the maximum of the reconstructed field. Replacing $A_1$ with a flat amplitude tests what the tilt alone provides, which corresponds to a measurement on a \emph{single} plane. Lateral recovery is tested on \HASPA\ fields steered by $2.25$ and $4.35$~mm with the true skull and inverted with the true and wrong skull models. Other controls and a noise sweep are given in Supplementary Section~S1.

\section{Results}
\label{sec:Results}
\subsection{The Extended Split-Step Removes the First-Order Errors}
\label{sec:results_analytic}
\begin{table}[!t]
\centering
\caption{Phase Error (rad) and Amplitude Through a $7.5$~mm Bone Layer}
\label{tab:analytic}
\footnotesize\setlength{\tabcolsep}{3.5pt}
\begin{tabular}{lcccccc}
\toprule
 & \multicolumn{2}{c}{\HASA} & \multicolumn{2}{c}{split-step} & \multicolumn{2}{c}{\HASPA} \\
\cmidrule(lr){2-3}\cmidrule(lr){4-5}\cmidrule(lr){6-7}
Angle, speed (m/s) & phase & amp. & phase & amp. & phase & amp. \\
\midrule
$0^\circ$, $1900$ & $+0.66$ & $1.37$ & $0.00$ & $1.00$ & $-0.02$ & $1.00$ \\
$0^\circ$, $2165$ & $+1.45$ & $1.81$ & $0.00$ & $1.00$ & $-0.04$ & $0.99$ \\
$0^\circ$, $2500$ & $+2.40$ & $2.40$ & $0.00$ & $1.00$ & $-0.06$ & $0.99$ \\
$20^\circ$, $2165$ & $+1.87$ & $1.96$ & $+0.95$ & $1.00$ & $-0.09$ & $0.98$ \\
$26.6^\circ$, $2165$ & $+2.31$ & $2.09$ & $+1.85$ & $1.00$ & $-0.15$ & $0.93$ \\
\bottomrule
\end{tabular}
\\[3pt]\parbox{\columnwidth}{\footnotesize Gaussian beam ($\sigma=4.5$~mm) at $0.95$~MHz, $\Delta z=150~\mu$m. Phase is relative to the exact plane-wave delay, amplitude to the exact value of $1$; at oblique incidence the amplitude is the RMS over the $-10$~dB footprint relative to water.}
\end{table}

\begin{figure*}[!tp]
\centering
\includegraphics[width=\textwidth]{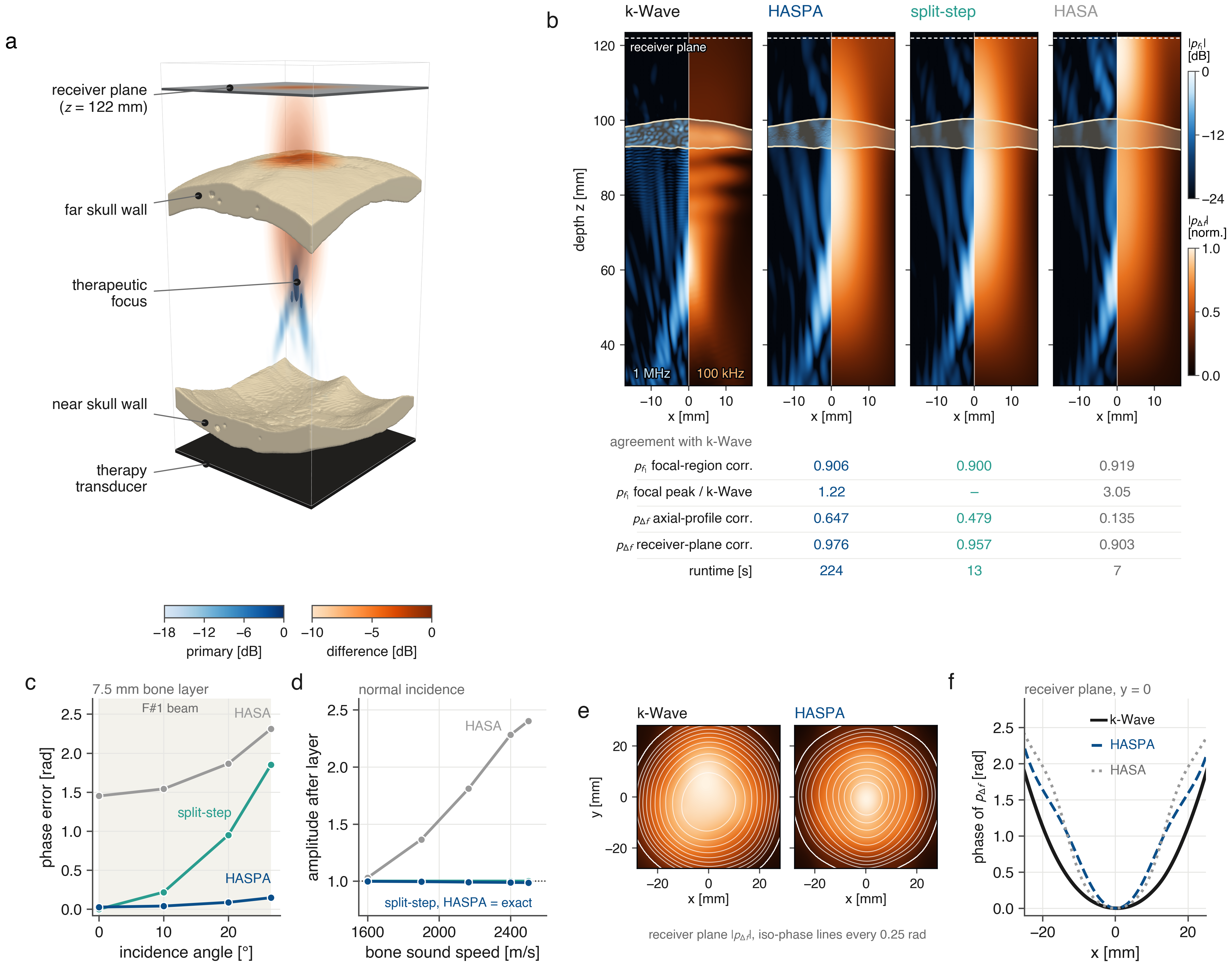}
\caption{\HASPA\ predicts the transcranial primary and difference fields. (a)~\HASPA\ prediction in the skull: primary (blue) and difference field (orange), each normalized; the bone surface and the receiver plane are tinted by the local field, which shows where the difference field leaves the skull. (b)~Central $xz$ plane from k-Wave and three one-way models: $|\pfo|$ (left half of each map) and $|\pfd|$ (right half), with agreement metrics and runtime below. (c)~Phase error through a $7.5$~mm bone layer ($2165$~m/s) versus incidence angle. (d)~Amplitude after the layer versus bone speed (exact value $1$). (e)~$|\pfd|$ at the receiver plane with iso-phase lines every $0.25$~rad. (f)~Phase of $\pfd$ along $y=0$ at the receiver plane.}
\label{fig:forward}
\end{figure*}

We first asked whether \HASPA\ removes the errors of \HASA\ in a homogeneous bone layer (Fig.~\ref{fig:forward}c,d; Table~\ref{tab:analytic}). The errors of \HASA\ follow the theory. At normal incidence its phase error grows from $0.66$ to $2.40$~rad between $1900$ and $2500$~m/s, and its gain from $1.37$ to $2.40$, within a few percent of the closed-form values (Supplementary Table~S2). The split-step is exact at normal incidence but reaches $1.85$~rad at $26.6^\circ$, the edge of the $F\#1$ beam. \HASPA\ stays within $0.15$~rad and $7\%$ in amplitude at all angles tested. The extended split-step thus provides the accurate primaries that the difference-frequency source requires.

\subsection{\HASPA\ Reproduces the Full-Wave Fields in the Skull}
\label{sec:results_validation}
\begin{table}[!t]
\centering
\caption{Forward Models Compared With k-Wave}
\label{tab:forward}
\footnotesize\setlength{\tabcolsep}{3.5pt}
\begin{tabular}{lccc}
\toprule
 & \HASA & split-step & \HASPA \\
\midrule
$\pfo$ axial focus error (mm) & $0.0$ & $+1.8$ & $+1.5$ ($+1.2$) \\
$\pfo$ axial profile corr. & $0.982$ & $0.964$ & $0.968$ \\
$\pfo$ lateral profile corr. & $0.970$ & $0.953$ & $0.949$ \\
$\pfo$ focal-region corr. & $0.919$ & $0.900$ & $0.906$ ($0.909$) \\
$\pfo$ focal peak / k-Wave & $3.05$ & -- & $1.22$ ($1.37$) \\
$\pfd$ axial profile corr. & $0.135$ & $0.479$ & $0.647$ ($0.613$) \\
$\pfd$ receiver-plane corr. & $0.903$ & $0.957$ & $0.976$ ($0.974$) \\
$\pfo$ receiver level / k-Wave & -- & -- & $3.0$ ($3.9$) \\
$\pfd$ receiver level / k-Wave & -- & -- & $2.7$ ($3.6$) \\
Runtime (s) & $7$ & $13$ & $224$ ($71$) \\
\bottomrule
\end{tabular}
\\[3pt]\parbox{\columnwidth}{\footnotesize Parentheses: \HASPA\ without the interface transmission, where different. Focal-region and receiver-plane correlations are complex. --: not evaluated.}
\end{table}

We next tested \HASPA\ against k-Wave in the skull geometry (Fig.~\ref{fig:forward}; Table~\ref{tab:forward}). The primary converges to a compact focus between the layers, whereas the difference field is generated along the whole high-intensity region and leaves the head as a broad beam. The \HASPA\ focus lies $1.5$~mm from the k-Wave focus, with a focal-region correlation of $0.906$ and a focal pressure $22\%$ higher; \HASA\ overestimates the focal pressure threefold. At the receiver plane, the complex correlation of the difference field is $0.976$ for \HASPA\ ($0.19$~rad RMS phase error) and $0.903$ for \HASA. No one-way model reproduces the standing waves in front of the far layer, and \HASPA\ overestimates the absolute level of the external difference field by a factor of $2.7$, because the layers act as thick resonant plates for the primaries (Supplementary Section~S5). \HASPA\ therefore reproduces the spatial structure on which localization relies, but not the absolute level.

\subsection{The Difference-Frequency Field Is Detectable Outside the Skull}
\label{sec:results_beacon}
Can this field be detected outside the head? In k-Wave, a $1$~kPa oscillation at $100$~kHz persists for the duration of the burst (Fig.~\ref{fig:schematic}b). Its spectral line stands $30$~dB below the primary peak on axis (Fig.~\ref{fig:schematic}d), and averaged over the central patch its amplitude is $1.09$~kPa, $33$~dB below the primaries. The linear superposition of two tones has no component at $\Delta f$, and the amplitude grows as the source pressure to the power $2.00$ (Fig.~\ref{fig:schematic}e), which confirms its nonlinear origin. The three runs span focal exposures from neuromodulation to thermal therapy (mechanical index $0.6$, $1.3$ and $3.2$), with external amplitudes of $44$~Pa, $174$~Pa and $1.09$~kPa. These are well above the noise of standard piezoceramic receivers, below $1$~Pa in the gate bandwidth, so detection is not the limiting factor.

\subsection{The Difference Field Keeps a Smooth Wavefront}
\label{sec:results_fields}
\begin{figure*}[!tp]
\centering
\includegraphics[width=\textwidth]{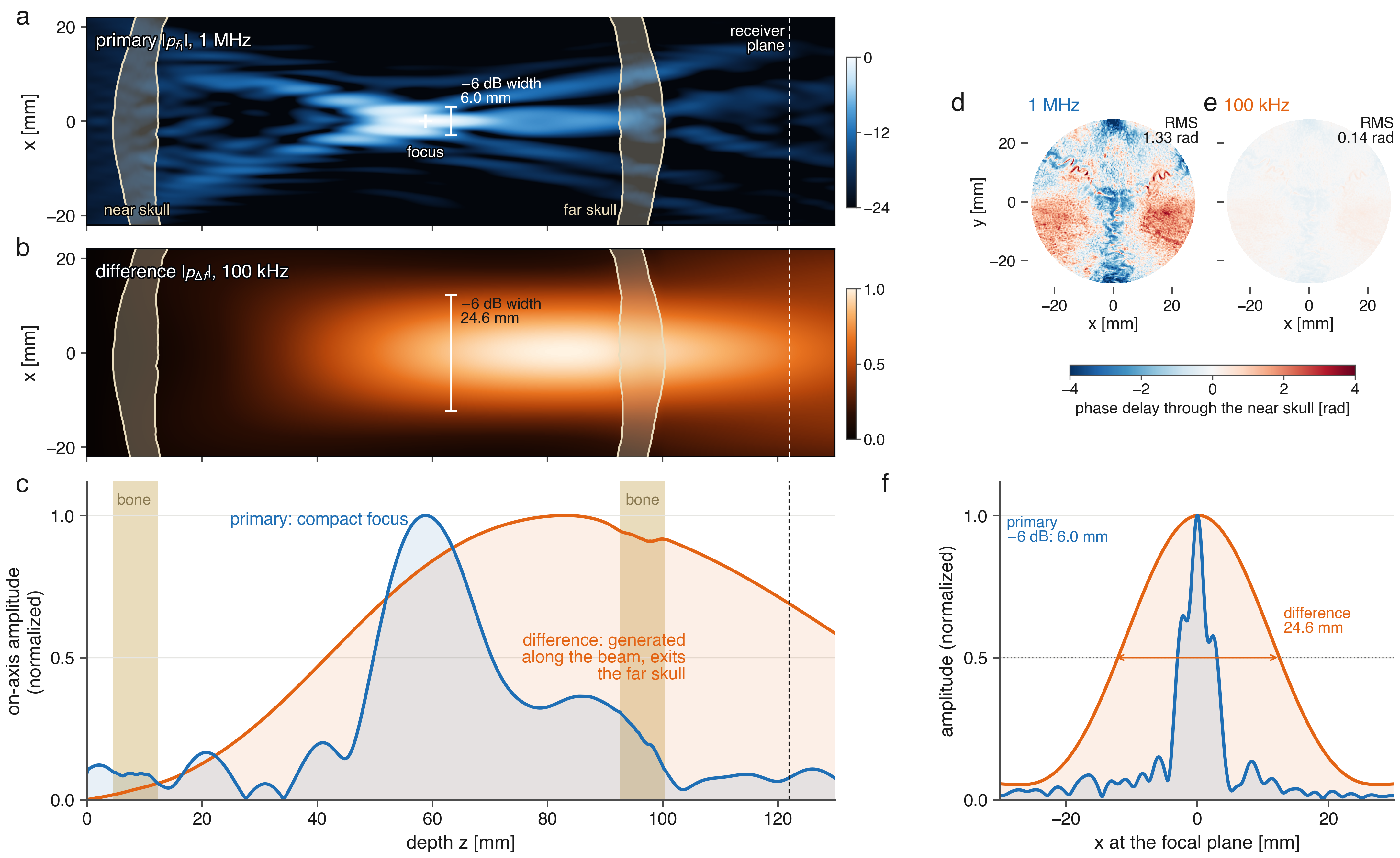}
\caption{Why the difference field survives the skull. (a)~Primary and (b)~difference field predicted by \HASPA\ on the central $xz$ plane; brackets mark the $-6$~dB width at the focal plane. (c)~On-axis profiles on the same depth axis. (d), (e)~Phase imposed by the near skull layer at $1$~MHz and $100$~kHz, on one color scale. (f)~Lateral profiles at the focal plane.}
\label{fig:fields}
\end{figure*}

Why does this field stay smooth when the primaries that generate it arrive speckled? Fig.~\ref{fig:fields} shows two reasons. First, its source is extended: the primary focus is $6.0$~mm wide at $-6$~dB, whereas the difference field keeps growing beyond the focus and is $24.6$~mm wide at the focal plane (Fig.~\ref{fig:fields}a--c,f), so its radiation averages over the fine structure of the primaries. Second, skull aberration scales with frequency: the near layer imposes $1.33$~rad RMS at $1$~MHz but only $0.14$~rad at $100$~kHz (Fig.~\ref{fig:fields}d,e). The external wavefront can therefore be predicted by a one-way model and read for low-order geometric information.

\subsection{The Wavefront Encodes Lateral but Not Axial Displacement}
\label{sec:results_information}
\begin{figure*}[!tp]
\centering
\includegraphics[width=\textwidth]{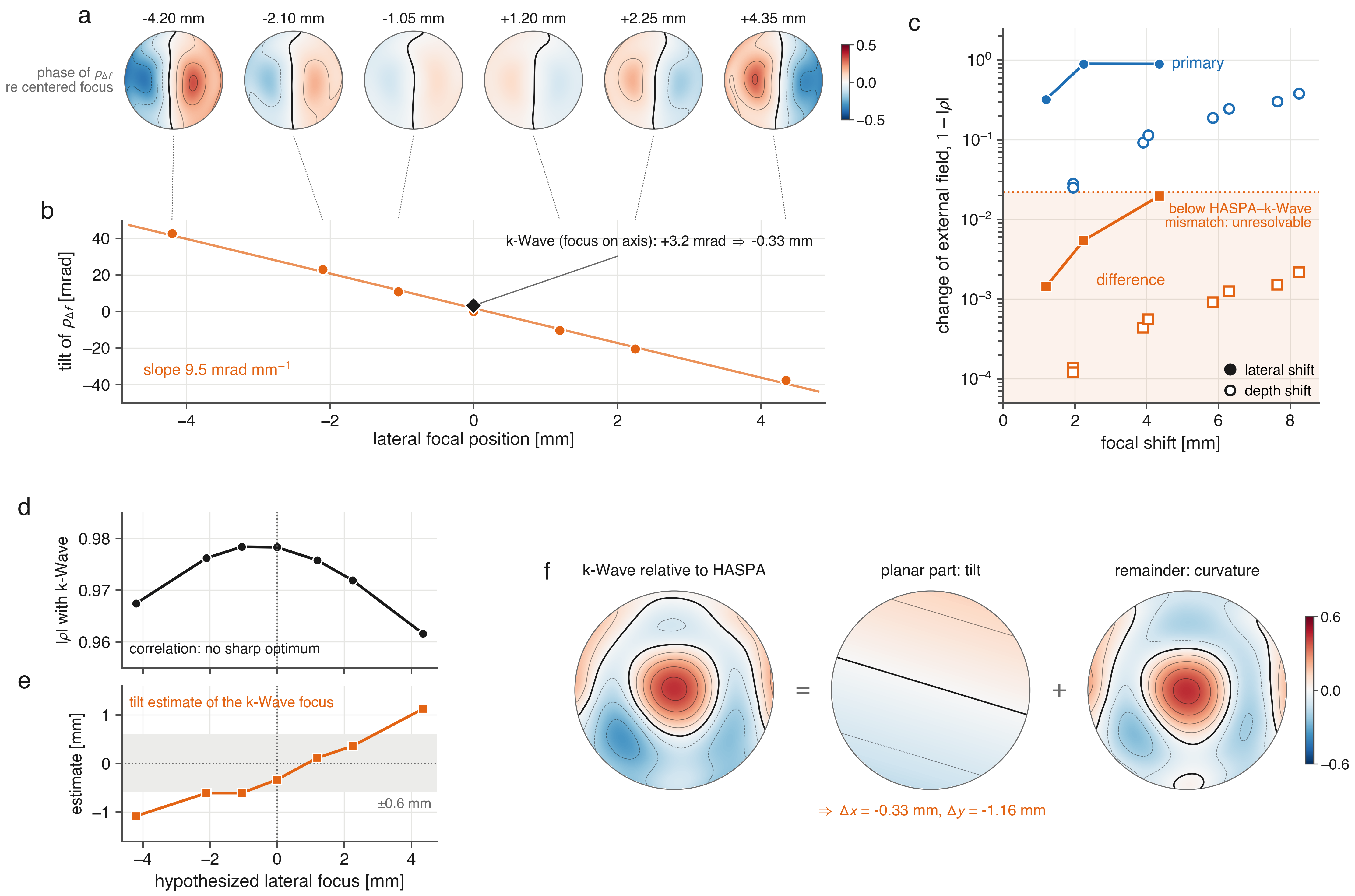}
\caption{The external wavefront encodes lateral focal displacement. (a)~Phase of $\pfd$ at the receiver plane for \HASPA\ foci steered to the positions shown, relative to the centered focus (iso-phase lines every $0.1$~rad). (b)~Tilt versus lateral focal position with a linear fit; diamond: k-Wave relative to \HASPA\ for the centered focus. (c)~Change of the external field for lateral (filled) and axial (open) shifts; dotted line: \HASPA\ to k-Wave mismatch. (d)~Correlation of the k-Wave field with \HASPA\ fields steered to each hypothesized position. (e)~Focus estimated from the tilt for each hypothesis. (f)~Phase of the k-Wave field relative to \HASPA, split into its planar part (tilt) and the remainder.}
\label{fig:information}
\end{figure*}

We then asked what the external field reveals about the focus. Its spatial distribution changes little (Fig.~\ref{fig:information}c): by $0.14$ to $2.0\%$ for lateral shifts of $1.2$ to $4.35$~mm and by at most $0.22\%$ for axial shifts of up to $8$~mm, all below the $2.2\%$ mismatch between \HASPA\ and k-Wave. Depth therefore cannot be found by matching the model to the measurement (Supplementary Fig.~S1a).

Lateral position, by contrast, is encoded in the wavefront. Steering the focus tilts it linearly, by $9.5$~mrad/mm over $\pm4$~mm (Fig.~\ref{fig:information}a,b), with a residual equivalent to $0.14$~mm. This is two thirds of the $14.5$~mrad/mm expected for a compact source at the focus, because the source extends along the beam and its apparent phase center lies about $27$~mm from the transducer; the slope must therefore be calibrated for each transducer and target depth.

The full-wave field supports the estimate for the focus on axis: its tilt relative to \HASPA\ corresponds to an offset of $-0.33$~mm in $x$, and changes by at most $0.15$~mm with the wrong skull models. In $y$, where no reference plane was recorded, the tilt implies $-1.16$~mm, which remains to be verified. Correlation with steered \HASPA\ fields has no sharp optimum, whereas the tilt places the focus within about $0.6$~mm of the axis for hypotheses within $\pm2$~mm (Fig.~\ref{fig:information}d,e). The remaining phase difference is mostly curvature, which the tilt estimator rejects (Fig.~\ref{fig:information}f). A receiver pitch of $7.5$~mm ($8\times8$ elements) changes the estimates by no more than $0.02$~mm. The external field thus provides lateral position through a feature that a coarse array can read, but not depth.

\subsection{Tilt Correction Recovers the Lateral Focus}
\label{sec:results_inverse}
\begin{table}[!t]
\centering
\caption{Lateral / Depth Error (mm) of the Reconstructed Focus}
\label{tab:lateral}
\footnotesize\setlength{\tabcolsep}{3pt}
\begin{tabular}{llccc}
\toprule
Field & Case & True skull & Speed $+5\%$ & Shift $1$~mm \\
\midrule
\multirow{3}{*}{\shortstack[l]{Steered\\$2.25$~mm}} & (a) & $-2.10$ / $+0.15$ & $-2.10$ / $0.00$ & $-2.25$ / $-0.45$ \\
 & (b) & $+0.15$ / $-0.15$ & $+0.15$ / $-0.60$ & $+0.15$ / $0.00$ \\
 & (c) & $+0.15$ / $0.00$ & $+0.15$ / $-0.45$ & $+0.15$ / $0.00$ \\
\midrule
\multirow{3}{*}{\shortstack[l]{Steered\\$4.35$~mm}} & (a) & $-4.20$ / $+0.30$ & $-4.20$ / $+0.15$ & $-4.35$ / $-0.30$ \\
 & (b) & $0.00$ / $+0.15$ & $0.00$ / $-0.45$ & $0.00$ / $0.00$ \\
 & (c) & $0.00$ / $0.00$ & $-2.40$ / $-4.80^{\dagger}$ & $0.00$ / $-0.15$ \\
\midrule
\multirow{3}{*}{\shortstack[l]{k-Wave,\\centered}} & (a) & $+0.15$ / $+1.05$ & $+0.15$ / $+0.90$ & $+0.15$ / $+0.75$ \\
 & (b) & $-0.15$ / $+1.50$ & $-0.15$ / $+1.05$ & $-0.45$ / $+1.20$ \\
 & (c) & $-0.15$ / $+1.20$ & $-0.30$ / $+0.75$ & $-0.45$ / $+1.05$ \\
\bottomrule
\end{tabular}
\\[3pt]\parbox{\columnwidth}{\footnotesize (a)~\iHASPA\ amplitude, \HASPA\ phase. (b)~Flat amplitude, tilt-corrected phase (single plane). (c)~\iHASPA\ amplitude, tilt-corrected phase. $^{\dagger}$A secondary lobe $7\%$ stronger than the focal lobe takes the maximum.}
\end{table}

\begin{figure*}[!tp]
\centering
\includegraphics[width=\textwidth]{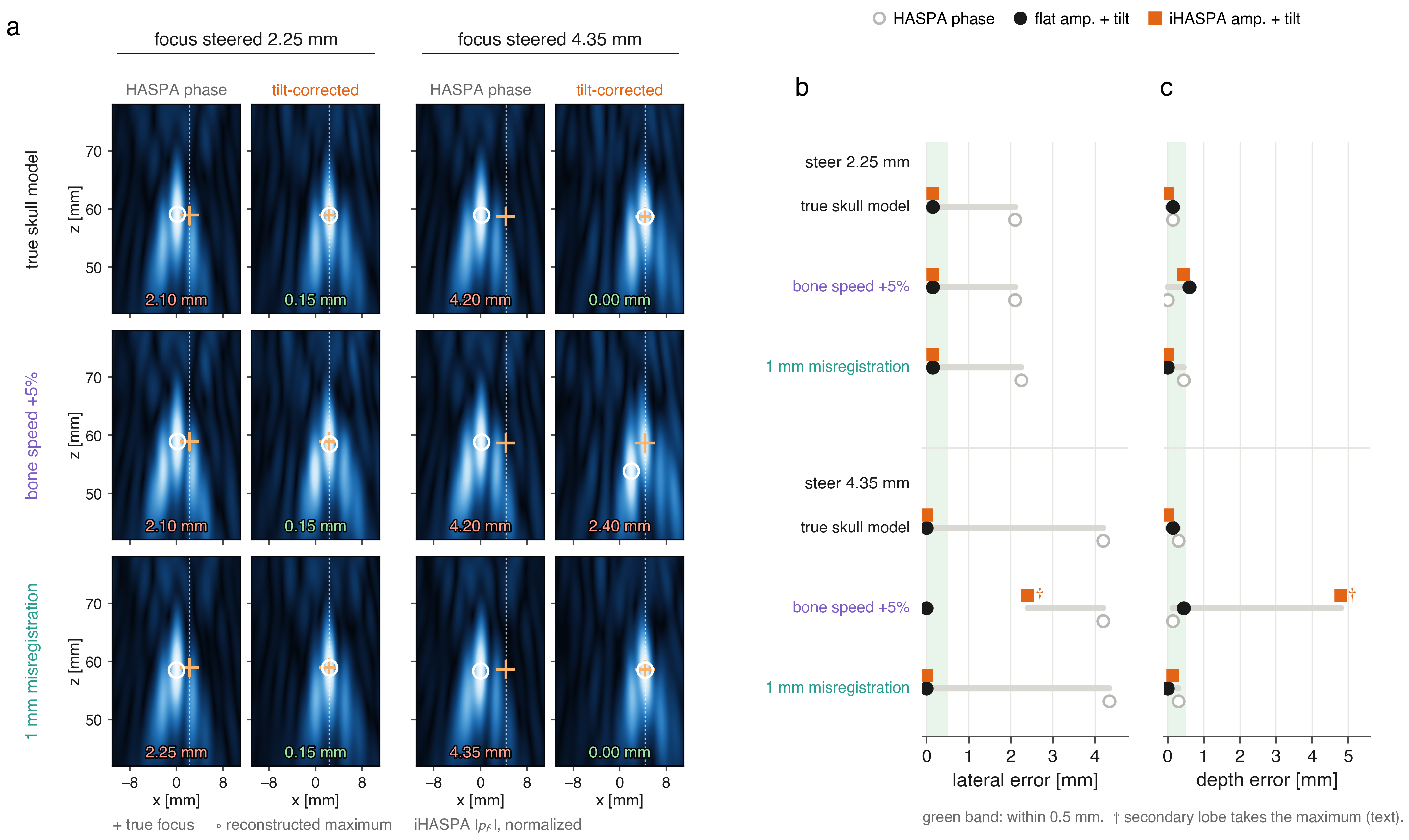}
\caption{Tilt-corrected back-propagation recovers the lateral focus. (a)~Reconstructed $|\pfo|$ for foci steered by $2.25$ and $4.35$~mm (columns) and three skull models (rows), with the \HASPA\ phase and with the tilt-corrected phase; numbers are absolute lateral errors. (b)~Lateral and (c)~depth error for the \HASPA\ phase (open), the tilt-corrected phase with flat amplitude (black) and with the \iHASPA\ amplitude (orange). $^{\dagger}$A secondary lobe $7\%$ stronger than the focal lobe takes the maximum.}
\label{fig:inversion}
\end{figure*}

Finally, we tested whether the tilt improves the reconstruction (Fig.~\ref{fig:inversion}; Table~\ref{tab:lateral}). With the \HASPA\ phase alone, the reconstructed focus stays at the predicted position and the lateral error equals the steer. With the tilt-corrected phase and a flat amplitude, the lateral position is recovered to within $0.15$~mm and the depth to within $0.6$~mm for both steers and all three skull models. The measured amplitude gives the same lateral result except in one case ($4.35$~mm steer, bone speed $+5\%$), where a secondary lobe $7\%$ stronger than the focal lobe takes the maximum. The lateral information is therefore contained in the phase gradient, and a single measurement plane suffices. For the centered k-Wave field with the \HASPA\ phase, the measured amplitude refines the depth by $0.3$~mm over the flat control, down to a signal-to-noise ratio of $30$~dB (Supplementary Section~S1).

\subsection{Runtime}
\label{sec:cost}
\HASPA\ computes the three fields on a $400\times400\times816$ grid in $224$~s on a laptop CPU, about eight times faster than the estimated solver time of k-Wave on a dedicated GPU ($30$~min; Supplementary Section~S3). Each inversion requires one comparable run, and the tilt itself takes a fraction of a second once the reference field is available, which is compatible with planning and with verification between sonications.

\section{Discussion}
\label{sec:discussion}
The difference-frequency field generated by a therapeutic beam is a measurable beacon of its lateral position. It emerges through the skull with a tenth of the aberration of the primaries, and its tilt gives the lateral position of the focus without an image of it. A $15$~mm wavelength can report submillimeter displacements because the tilt is a phase gradient integrated across a $50$~mm aperture: the estimate is limited by phase precision, not by the wavelength. Depth is not encoded because the source is phase matched along the beam, so that an axial shift changes neither the direction nor the arrival time of the wavefront. Receivers that view the beam from the side, for which depth is a lateral coordinate, are a possible route to depth.

For implementation, lateral verification needs one plane of receivers at half the difference-frequency wavelength, a transmitter that radiates both tones, and a reference field from \HASPA. Because the beacon radiates forward, the receiver belongs on the far side of the head, as in an opposed or hemispheric arrangement. The same measurement can also flag errors of the patient model, since the external field is predicted accurately. The approach should transfer to the lower frequencies of clinical systems with a recalibrated slope: at $650$~kHz, with the same $\Delta f$, the aberration advantage falls from tenfold to about sixfold (Supplementary Section~S5).

The amplitude of the beacon offers a natural extension. Because it scales with the square of the transmitted pressure, it could track relative changes in exposure after a calibration. An absolute estimate of the focal pressure would further require a model of the transmission through the far layer and of bone absorption, and experimental verification.

Several limitations apply. The study is computational and uses one skull, one transmit geometry and water-like absorption. The tilt calibration and the steered foci were computed with \HASPA; the full-wave reference covers only the focus on axis. The steered reconstructions therefore test the correction and its robustness to skull errors, not the full-wave physics. Full-wave runs with steered foci, and experiments with a low-frequency array and a hydrophone reference in ex vivo skulls, are the next steps.

\section{Conclusion}
\label{sec:conclusion}
The difference-frequency field generated by tFUS leaves the head with a wavefront that tilts in proportion to the lateral position of the focus. \HASPA\ predicts this field through the skull in minutes on a laptop, and \iHASPA\ uses the tilt to recover the lateral position of steered foci to within $0.15$~mm in simulation, with correct and with wrong skull models, from a single measurement plane. A low-frequency receiver array could therefore verify lateral targeting during transcranial therapy, and its amplitude offers a natural extension to pressure monitoring.

\section*{Conflict of Interest}
P.~P.~Dash and C.~D.~Arvanitis are inventors on a pending U.S. patent application (No.~19/914,282) related to the \HASPA\ framework described in this work.

\bibliographystyle{IEEEtran}
\bibliography{bstctl,refs,refs_sjs}
\end{document}